# Interface Engineering Enhances Thermal Cycling Stability of Triple-Cation Perovskite Solar Cells under Low-Earth-Orbit Conditions

Sahil Verma, Lethy Krishnan Jagadamma

*Energy Harvesting Research Group, School of Physics & Astronomy, SUPA, University of St Andrews, North Haugh, St Andrews, Fife KY16 9SS, United Kingdom*

lkj2@st-andrews.ac.uk

## Abstract:

Halide perovskite solar cells offer substantial potential for space photovoltaic applications due to their high specific power and excellent radiation hardness; however, their thermal stress resilience under harsh space-related conditions remains a major hurdle to overcome. Here, we investigate the influence of solvent-mediated modification of the transport layer (2-(9H-carbazol-9-yl)ethyl)phosphonic acid (2PACz) interface on the photovoltaic performance and thermal cycling stability of triple cation-based perovskite solar cells under simultaneous simulated low Earth orbit (LEO) stressors, including extreme temperatures (-150 °C to +150 °C), AM0-equivalent illumination, and vacuum. Our study reveals that selective solvent facilitated interface engineering is effective in enhancing *in-situ* thermal cycling resilience, drastic reduction of temperature coefficient of efficiency (-0.4%/°C to -0.06%/°C) and better performance recovery (~85%). Systematic investigations targeted at the bottom buried interface and completed device stack unravelled the reasons as favourable energetic alignment, conduciveness for residual strain relaxation and suppression of leakage or shunt paths due to intact robust 2PACz/perovskite interface after the solvent wash. These findings highlight the importance of buried-interface engineering in determining the stability and recovery behaviour of perovskite solar cells under space-relevant conditions.

## 1. Introduction

Metal halide perovskite solar cells (PSCs) have attracted considerable interest as emerging photovoltaic technologies for both terrestrial and space applications owing to their high-power conversion efficiencies (PCEs), low-temperature processing, tunable optoelectronic properties, and lightweight [1], [2][3] . Their high power to weight ratio ~30-40 W/g, scalable fabrication and reported tolerance to certain forms of space radiation make them particularly attractive for spacecraft and satellite power systems, where payload mass and energy generation are critical considerations [4]. More than 90% of the objects being launched is targeted to the Low Earth Orbit (LEO) region, where small satellites and mega constellations are rapidly rising. Despite the above advantages of PSCs, their reliable operation under the harsh environmental conditions encountered in space remains an important challenge. In addition to energetic particle irradiation and ultraviolet exposure, space-based photovoltaic systems must withstand high vacuum ($10^{-6}$ to $10^{-9}$ mbar), and substantial temperature fluctuations (±140 ºC AIAA S-111A), which can influence the structural integrity and photovoltaic performance of the constituent materials and interfaces [5], [6] due to their differences in the thermal expansion coefficient [7][8] . Repeated thermal exposure may also accelerate ion migration, alter defect distributions, and affect interfacial charge transport and recombination processes [9] . Consequently, degradation under thermal cycling may originate not only from changes in the perovskite absorber but also from deterioration of the interfaces between the absorber and adjacent charge-transport layers. Recent studies investigating perovskite photovoltaics under space-relevant thermal environments have highlighted the importance of interfacial stability and thermomechanical compatibility in maintaining device performance [10], [11], [12] .

Triple-cation (TCA) perovskites incorporating caesium (Cs), formamidinium (FA), and methylammonium (MA) have attracted considerable interest because compositional engineering improves phase stability, reproducibility, and photovoltaic performance [13]. However, their suitability for space photovoltaic applications depends on their ability to survive repeated and extreme temperature variations, which can induce structural degradation, thermomechanical stress, and interfacial instability. Previous investigations have demonstrated the temperature-dependent limitations of triple-cation perovskite solar cells. For instance, an *in-situ* transmission electron microscopy study examined the thermal degradation of Cs/FA/MA-based devices between 85 and 170 °C, reporting that triple-cation devices maintained limited photovoltaic functionality at +150 °C but failed at +170 °C [14] . More recently, Li et al. demonstrated improved thermal cycling resilience in triple-cation *p–i–n* devices incorporating dipolar polymer additives, with devices exhibiting minimal fatigue during cycling between -60 and +80 °C [15]. Sun et al. investigated wide-bandgap triple-cation perovskite solar cells under rapid illumination-assisted thermal cycling between 5 and 80 °C, with temperature changes of approximately 10 °C $min^{-1}$, revealing substantial initial performance degradation followed by temperature-dependent fluctuations in photovoltaic parameters [16]. Yilmaz et al., further investigated thermal fatigue under space-relevant temperature trips between -80 and +80 °C, demonstrating that reinforcing grain boundaries and buried interfaces improved device resilience, with optimised devices retaining 84% of their initial efficiency after 16 cycles [17] . From a space photovoltaic perspective, Krause et al., modelled the thermal response of triple-cation perovskite photovoltaic devices operating in low Earth orbit, highlighting the influence of orbital illumination, eclipse conditions, and device architecture on temperature fluctuations and thermomechanical stress [18] . More directly, Yun et al., examined triple-cation perovskite devices employing different organic hole-transport interfaces, including MeO-2PACz, under space-like vacuum and thermal cycling conditions between -40 and +90 °C, demonstrating the critical role of interfacial stability in maintaining photovoltaic performance [19] . Furthermore, extreme vacuum–thermal cycling studies on $FAPbI_3$-based devices have revealed absorber decomposition and interfacial ion migration over a wider temperature range of approximately -123 to +157 °C, although these findings do not directly establish the behaviour of Cs/FA/MA triple-cation compositions [20]. Collectively, these studies demonstrate progress in understanding the thermal resilience of perovskite photovoltaics but also highlight the limited experimental understanding of triple-cation device stability across wider space-relevant temperature ranges. In particular, the influence of solvent-mediated modification of the 2PACz/perovskite interface on device degradation and subsequent recovery following extreme stressed thermal cycling between −150 and +150 °C which closely match with the qualification test range for LEO solar panels remains insufficiently understood.

In this work, we investigate the solvent-induced interfacial modification of triple-cation perovskite solar cells using ethanol (ET) and N,N-dimethylformamide (DMF), with untreated (2-(9H-carbazol-9-yl)ethyl)phosphonic acid (2PACz) devices serving as controls. The *in-situ* thermal response of the devices is simultaneously evaluated under the LEO like stress conditions: (i) for the temperature range -150 to +150 ºC (for a period of 90 minute per cycle), which is 10 ºC higher than the standard qualification testing range required for space solar cells and with a ramp rate of 13°C/min (ii) AM0-like illumination **[Figure S1]** (iii) vacuum $\sim 10^{-3}$ to $10^{-4}$ mbar (iv) with and without electrical bias. To the best of our knowledge, this is the first study to investigate the thermal cycling stability of triple-cation perovskite solar cells across such an extended temperature range while simultaneously subjecting the devices to LEO-relevant environmental stressors. The evolution of power conversion efficiency (PCE), short circuit current density ($J_{SC}$), open circuit voltage ($V_{OC}$), and fill-factor (FF) is monitored. Device characteristics are compared before thermal stressing, immediately after exposure, and following a 48-h recovery period (under dark) to evaluate performance retention and reversibility. Our study reveals that the interface engineering improves the *in-situ* thermal cycling stability, performance recovery and drastic reduction of temperature coefficient of PCE from 0.4%/°C to 0.06%/°C (for RT to 150 °C heating). Detailed microstructural and optoelectronic characterisation of solvent treated 2PACz films, triple cation perovskite films grown on such 2PACz films and the corresponding completed devices imply, the performance enhancement mainly originates from (i) favourable shift in the energetic alignment, (ii) improved charge extraction, (iii) reduced leakage (shunt) loss and (iv) residual strain relaxation. The well-oriented and densely packed 2PACz interface permits the devices with ET-treated 2PACz to sustain an accelerated thermal stressing (temperature ramp rate of 30°C/min) of 10 cycles, still retaining ~65% of original PCE for this extreme thermal stressing between −150 and +150 °C. Thus, by correlating photovoltaic performance with complementary material characterisation, this study explores the potential of solvent-mediated interface engineering as an approach to improving the thermal cycling resilience of triple-cation PSCs for space-relevant applications.

## Results and Discussion

A typical 2PACz molecule consists of a carbazole group and a phosphonic acid anchoring group. The phosphonic acid group binds to the ITO substrate via P–O–In / P–O–Sn covalent bond linkages, while the carbazole unit governs energetic alignment, hole extraction, and perovskite crystallization [21] [22] .However, 2PACz deposition on ITO can leave agglomerated, loosely bound, or disordered regions which exposes the reactive hydroxyl groups on the ITO substrate which act as interfacial trap sites. Ethanol and DMF are chosen as rinse solvents as they are the deposition solvent for 2PACz and the standard precursor solvent for halide perovskites, respectively. **Figures1 (a)–(c)** present static water contact angle (WCA) measurements performed on ITO/2PACz films treated without any solvent (control), and following post-treatment with ethanol and DMF, respectively. The control 2PACz surface exhibits a WCA of 57.85°, indicating intermediate hydrophilicity that is consistent with the surface-wetting behaviour reported for carbazole-based self-assembled monolayers (SAM) functioning as hole transport layers (HTLs) such as (2-(9H-carbazol-9-yl)ethyl)phosphonic acid (2PACz), (2-(3,6-Dimethoxy-9H-carbazol-9-yl)ethyl)phosphonic acid (MeO-2PACz), and (4-(3,6-Dimethyl-9H-carbazol-9-yl)butyl)phosphonic acid (Me-4PACz) [23]. Surface wettability of these SAMs plays an important role in perovskite ink spreading and nucleation during film deposition, thereby influencing the resulting film morphology and coverage [24]. Insufficient wettability has been associated with incomplete or non-uniform perovskite coverage on monolayers-modified substrates, which can adversely affect the performance of single-junction perovskite solar cells [25]. Sequential ET and DMF post-treatment progressively increase the contact angle to 65.49° and 70.86°, indicating a shift toward a more hydrophobic monolayer surface. This trend is consistent with reports that ET rinsing of carbazole-SAM layers removes weakly physiosorbed, disordered bulk molecules while leaving a more compact, upright-oriented monolayer bound to the metal oxide through the phosphonic acid anchoring group [26] . This further rise in hydrophobicity after stronger polar solvent DMF treatment suggests an additional reorientation or densification of the carbazole moieties at the outer surface, which is expected to modulate both the surface free energy available for perovskite nucleation and the effective dipole presented to the absorber [24] .

**Figure 1(d)** reports photoemission yield spectroscopy (PYS) data for the control, ET, and DMF-treated ITO/2PACz films, plotted as the cube root of photoemission intensity, $(PE)^{1/3}$, against incident photon energy [27], [28] . The control 2PACz film shows a photoemission onset near 5.9 eV, which is broadly consistent with previously reported ionization energies of 2PACz of approximately 5.7–5.8 eV measured by photoelectron spectroscopy [29]. The ET and DMF treated films exhibit measurable shifts in onset energy (annotated as 5.6 eV regions in the plot), indicating a modification of the occupied density-of-states edge and, consequently, the effective ionization energy of the SAM surface[30]. The triple cation perovskite exhibits a measured Fermi level of −5.35 eV and an $E_g$ = 1.60 eV.

Figure 1(e) consolidates the PYS-derived ionization energies together with Kelvin probe (KP) work function values into a full energy-level diagram for the three 2PACz variants alongside the TCA. The HOMO decreases progressively across the series from –5.9 eV (control) to –5.6 eV (ET) to –5.6 eV (DMF), while the corresponding work function onset shifts from –5.5 eV toward shallower values. This trend indicates that solvent post-treatment tunes both the surface dipole (via KP-measured work function) and the frontier orbital position (via PYS-derived HOMO) of the 2PACz monolayer. Supported by the contact angle results **(Figure 1a–c),** this shift reflects the removal of surface-bound hydrophilic aggregates and the subsequent exposure of carbazole head group which determines the energetic alignment with respect to the perovskite active layer [22] .

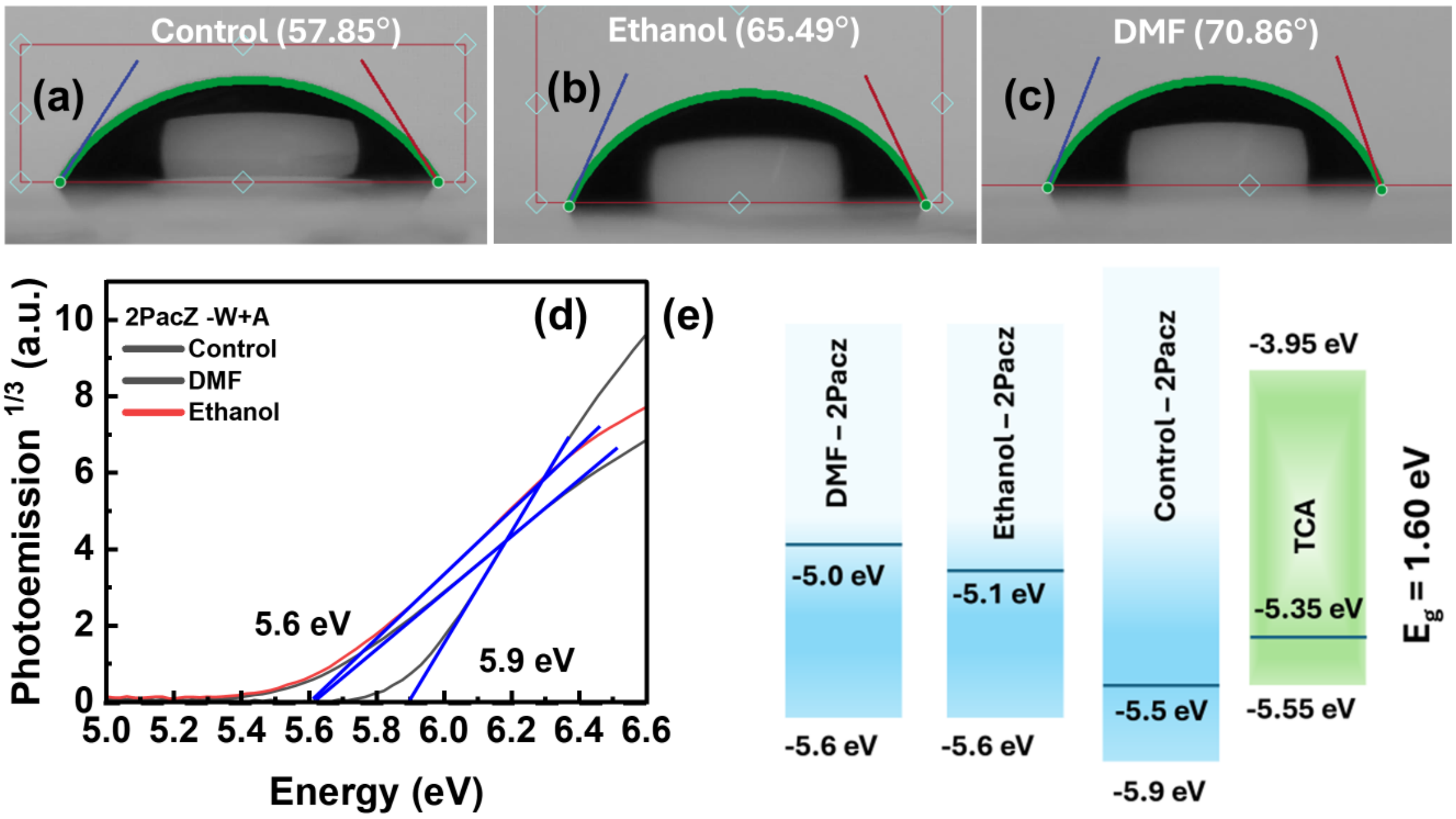

**Figure 1:** (a–c) WCA of ITO substrates coated with (a) pristine 2PACz (control), (b) ET-washed 2PACz, and (c) DMF-washed 2PACz. (d, e) Energy-level alignment of pristine and solvent-washed 2PACz HTLs, determined using APS and KP measurements.

Following the interfacial and energetic alignment characterization of the solvent-modified 2PACz SAMs, TCA was deposited on top of the control, ET, and DMF-treated 2PACz layers to evaluate how the underlying HTL surface chemistry translates into absorber crystallinity, morphology, and optoelectronic quality. As shown in **Figure 2(a)**, all three films display the characteristic diffraction pattern of a cubic α-phase triple-cation perovskite, with reflections indexed to the (100), (110), (111), (200), (210), (211), and (220) planes. This peak assignment is consistent with prior reports on Cs/FA/MA mixed-cation perovskite films, where the strong (100)-family reflections near 13.7° and higher-order indexed at 14.2°, 19.4°, 24.2°, 28.0°, 31.4°, and 40.2° to the (100), (110), (111), (200), (210), and 211/(220)-family planes [4]. The retention of similar X-ray diffraction profile for the TCA films grown on pristine and solvent washed 2PACz films indicate that the post-treatment of the underlying 2PACz layer mainly modifies interfacial energetics and wettability without altering the bulk crystal structure or phase purity of the absorber. However, peak shift analysis of the main diffraction peak along (100) plane reveals a shift to lower diffraction angle, circa from 13.9° for the TCA films on control 2PACz layer to 13.75° (for DMF treated) and to 13.7° for ET-treated films **[Figure S2(a)]**. Considering the relatively larger thermal expansion coefficient of the 2PACz layer to the TCA films, an in-plane residual compressive strain may exist in the TCA films during their preparation. The thermal expansion coefficient of 2PACz is around

~100-150 $10^{-6}$ $K^{-1}$ and that of TCA is around 40-60 $10^{-6}$ $K^{-1}$. A comparison of the thermal expansion coefficient of different layers used in the present study is shown in **Figure S2(b)**. Thus, the observed shift of the main diffraction plane to, the lower diffraction angle for the TCA films grown on solvent treated 2PACz films imply a lattice expansion or relaxation of residual compressive strain. The removal of unreacted or physiosorbed 2PACz components by solvent washing can promote densely packed upright 2PACz monolayer promoting more uniform heterogeneous nucleation of TCA films relieving the residual compressive strain [21]

The steady-state photoluminescence (PL) spectra **[Figure 2 (b)]** show a single emission peak at ~765 nm for all three films as expected for Cs/FA/MA mixed-halide composition. However, the PL intensity is progressively quenched in the order control > ET > DMF, with the ET-treated stack showing the strongest suppression of the peak intensity relative to the control. Perovskite/HTL PL quenching is widely used as a proxy for interfacial hole-extraction efficiency, with lower PL intensity typically attributed to faster interfacial transfer of photogenerated holes into the underlying transport layer. Thus the systematically lower PL intensity for the DMF- and ethanol-treated substrates suggests that the solvent-modified 2PACz interfaces has suppressed interfacial recombination and extract holes more efficiently than the untreated control, in line with the reduced work function and beneficially shifted HOMO onset reported for these films in the energy-level diagram **(fig.1(e))**. Because ethanol is a low-boiling-point (78 °C) protic solvent possessing both hydrogen-bond donor and acceptor sites from its -OH group, compared to aprotic DMF, whose carbonyl group acts primarily as a hydrogen-bond acceptor, ET treatment can more effectively remove physisorbed residues and unreacted 2PACz. Thus ET treatment can yield a smoother, more densely packed monolayer, as evidenced by the increased surface contact angle and lowered interfacial energy barrier, thereby enabling more efficient hole extraction.[31], [32] .

In contrast to the SAM-only measurements, the PYS performed on the Glass/ITO/2PACz/perovskite-stack, **[Figure 2(c)]** shows the three treatments converging to a nearly identical ionization-energy onset of 5.55 eV, matching the TCA valence-band position in the energy-level diagram. This convergence indicates that once the perovskite overlayer fully covers the SAM, the measured photoemission onset is governed predominantly by the ionization energy of the perovskite absorber itself rather than by the underlying (buried) SAM, which is expected given the finite probing/escape depth (~10 nm) of PYS and the complete surface coverage of the absorber.

The FESEM images **(Figure 2(d–f))** reveal compact, closely packed polygonal grain like domains with well-defined domain boundaries in all three samples. The control sample exhibits irregular domain shapes and sizes. The ET rinsed sample shows a relatively uniform distribution of grains with fewer pronounced surface striations. In comparison, the DMF-rinsed sample also displays well-defined, faceted domains with relatively distinct boundaries. Quantitative grain-domain area analysis was subsequently performed using ImageJ to further compare the morphological differences. The FESEM images [**Figure 2. (d–f)]** and their corresponding domain-area distributions, fit to normal distributions **[Figure. S3],** show that the mean domain area increases from 0.028 $\mu m^2$ (control) to 0.030 $\mu m^2$ (ethanol) and 0.029 $\mu m^2$ (DMF), i.e., roughly a 3-7% increase in average domain area relative to the untreated samples. Previous studies have shown that solvent washing removes excess SAM material and modifies surface wettability promoting more uniform heterogeneous nucleation [33].

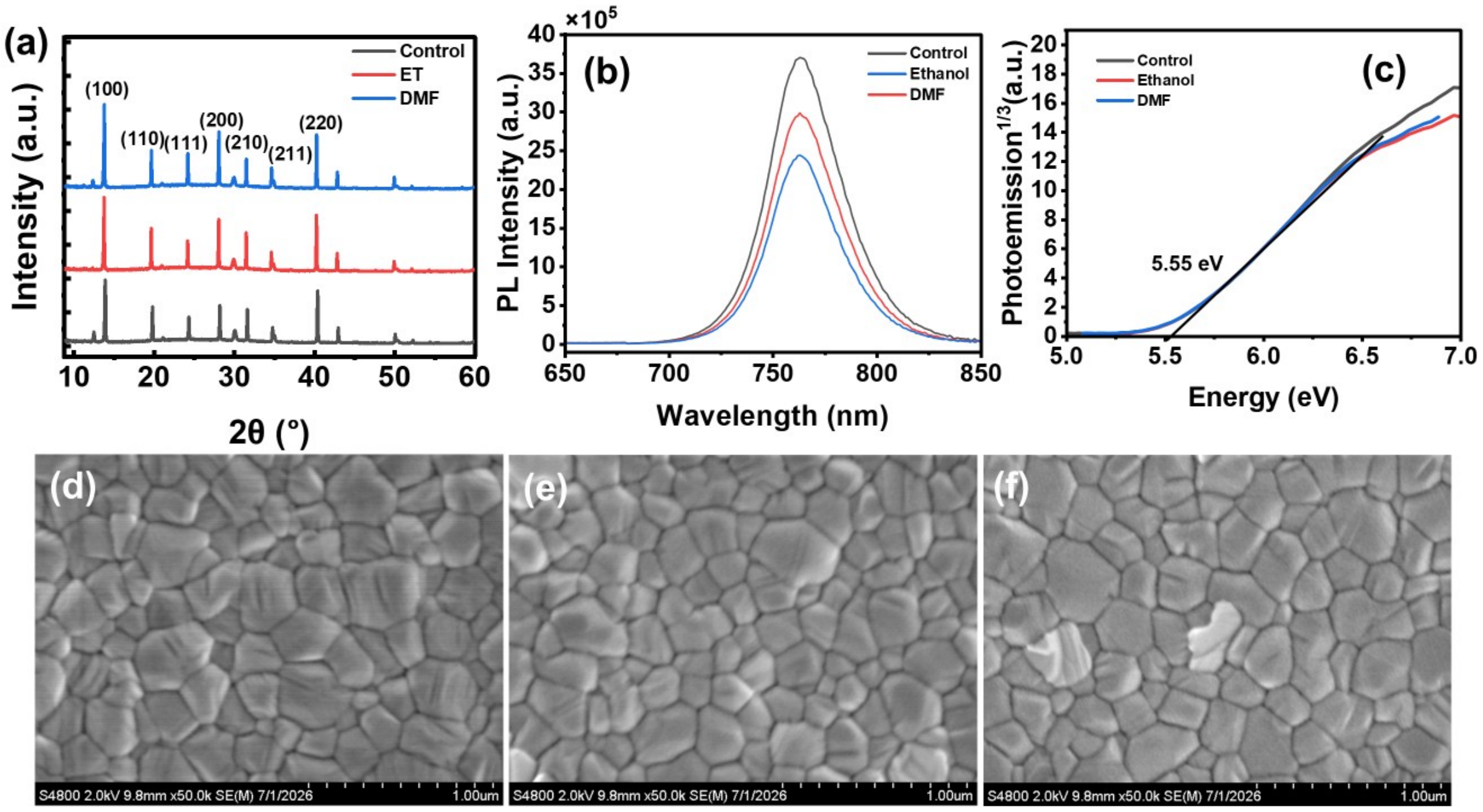

**Figure 2:** Structural, optical, and morphological characterization of TCA films deposited on pristine (control), ET-washed, and DMF-washed 2PACz HTLs. **(a)** XRD patterns showing the crystalline phases and characteristic diffraction peaks of TCA films under different surface treatments. **(b)** PL spectra of the corresponding TCA films. **(c)** Photoemission yield spectra of the exposed perovskite surfaces. **(d–f)** FE-SEM images showing the surface morphology of TCA films deposited on (d) control, (e) ET-washed, and (f) DMF-washed 2PACz HTLs, respectively, before thermal cycling.

Having established that 2PACz solvent post-treatment tunes both interfacial energetics and absorber quality without altering the intrinsic bandgap or crystal structure of the TCA film, complete *p-i-n* devices with the architecture ITO/2PACz/TCA/PCBM/BCP/Ag were fabricated for control, DMF, and ethanol treated HTLs and evaluated under both the standard terrestrial AM1.5G (100 $mW/cm^2$) reference spectrum and the AM0-like spectrum given in Supporting Information (Figure S1)**.**

Box-and-whisker statistics collected over the full device batch [forward (FW) and reverse (RV) scans] shown in **Figure 3** (a-h) follows a consistent trend across AM1.5G and AM0 like illumination conditions: median PCE, *FF*, and $J_{\mathrm{SC}}$ increase upon ethanol and DMF post-treatment relative to the control, while $V_{\mathrm{OC}}$ remains comparatively narrow-distributed and largely unaffected by HTL treatment **(panels a–d, AM1.5G; e–h, AM0)**. This is consistent with the structural and optical trends established earlier — larger perovskite domain size and reduced work function/ionization offset at the treated 2PACz/TCA interface manifest primarily as improved current collection ($J_{SC}$, *FF*) rather than a change in the built-in potential governing $V_{\mathrm{OC}}$. The interquartile ranges for DMF and ethanol are narrower than the control for PCE and FF, indicating improved batch-to-batch reproducibility for the treated HTLs, likely a consequence of the more uniform HTL surface as revealed from the contact-angle measurements [34], [35] .

The best-performing devices under AM1.5G (100 mW $cm^{-2}$) reach PCEs of 15.37–15.62% (control), 16.58–17.2% (DMF), and 16.8–17.08% (ethanol), representing a relative PCE improvement of approximately 10–12% for the treated HTLs over the control. This improvement is driven predominantly by $J_{\mathrm{SC}}$, which increases from ~18.8–19.2 mA $cm^{-2}$ (control) to ~20.5–20.7 mA $cm^{-2}$ (DMF, ethanol), consistent with the reduced non-radiative recombination inferred from the enhanced PL quenching and larger grain size discussed above. *FF* likewise improves modestly (75.5–76.9% control → up to 78.4% for DMF-RV), while $V_{OC}$ remains essentially unchanged (1.05–1.09 V) across all three HTLs, again supporting the conclusion that the SAM treatment primarily improves charge extraction/transport rather than shifting the interfacial band alignment enough to affect the open-circuit condition. The shunt resistance ($R_{sh}$) shows the clearest treatment-dependent trend, increasing from 957–1356 Ω $cm^2$ (control) to 1867–2415 Ω $cm^2$ (DMF) and to comparable values of 845–1160 Ω $cm^2$ (ethanol), while series resistance ($R_S$) decreases slightly for DMF (3.08–3.89 Ω $cm^2$) relative to control (3.59–4.11 Ω $cm^2$). Because $R_{sh}$ in the single-diode model reflects parasitic leakage pathways such as pinholes and shunting grain boundaries, while $R_{\mathrm{S}}$ reflects the cumulative resistance to charge extraction and transport through the stack, the higher $R_{\mathrm{SH}}$ and lower $R_{\mathrm{s}}$ obtained for DMF-treated devices are consistent with a cleaner, more continuous perovskite overlayer with larger grains and improved hole extraction at the buried 2PACz interface. Comparing FW and RV scans, all three HTLs show only modest *J-V* hysteresis of approximately +1.6% for control, +3.6% for DMF, and −1.7% for ethanol (— the latter indicating a slight inverted-hysteresis behavior), which is in the range typically reported for 2PACz-family SAM hole-selective contacts and is substantially lower than that commonly observed for doped organic HTLs such as Spiro-OMeTAD or PTAA.

Under the AM0-like space spectrum, all devices show systematically higher absolute PCEs (17.28–18.75%) than under AM1.5G (100 $mW/cm^2$). The same HTL-dependent ranking observed under AM1.5G is largely preserved: $J_{SC}$ increases from ~18.5–18.75 mA $cm^{-2}$ (control) to ~20.05–20.06 mA $cm^{-2}$ (DMF), with ethanol intermediate at ~18.7–18.8 mA $cm^{-2}$. Notably, the shunt resistance advantage of DMF treatment becomes even more pronounced under AM0 (up to 5542.5 $\Omega\ cm^2$ for DMF-FW, versus 1425–1582 $\Omega\ cm^2$ for control and 2304–3348 $\Omega\ cm^2$ for ethanol), suggesting that the improved defect passivation associated with DMF-treated films is particularly beneficial in suppressing leakage current. FF values are somewhat more scan-dependent under AM0 (e.g., DMF-FW = 71% vs. DMF-RV = 72.78%; control-FW = 75.65% vs. control-RV = 78.61%), and the corresponding PCE hysteresis indices (control ≈ 3.3%, DMF ≈ 2.8%, ethanol ≈ 6.4%) remain modest but slightly larger than under AM1.5G.

Collectively, the AM1.5G and AM0 device statistics confirm that the interfacial improvements identified structurally, morphologically, and optically translate directly into device-level gains — principally through enhanced $J_{SC}$ and $R_{SH}$ — with solvent-treated 2PACz yielding the improved overall combination of efficiency, shunt resistance, and hysteresis suppression under both illumination conditions.

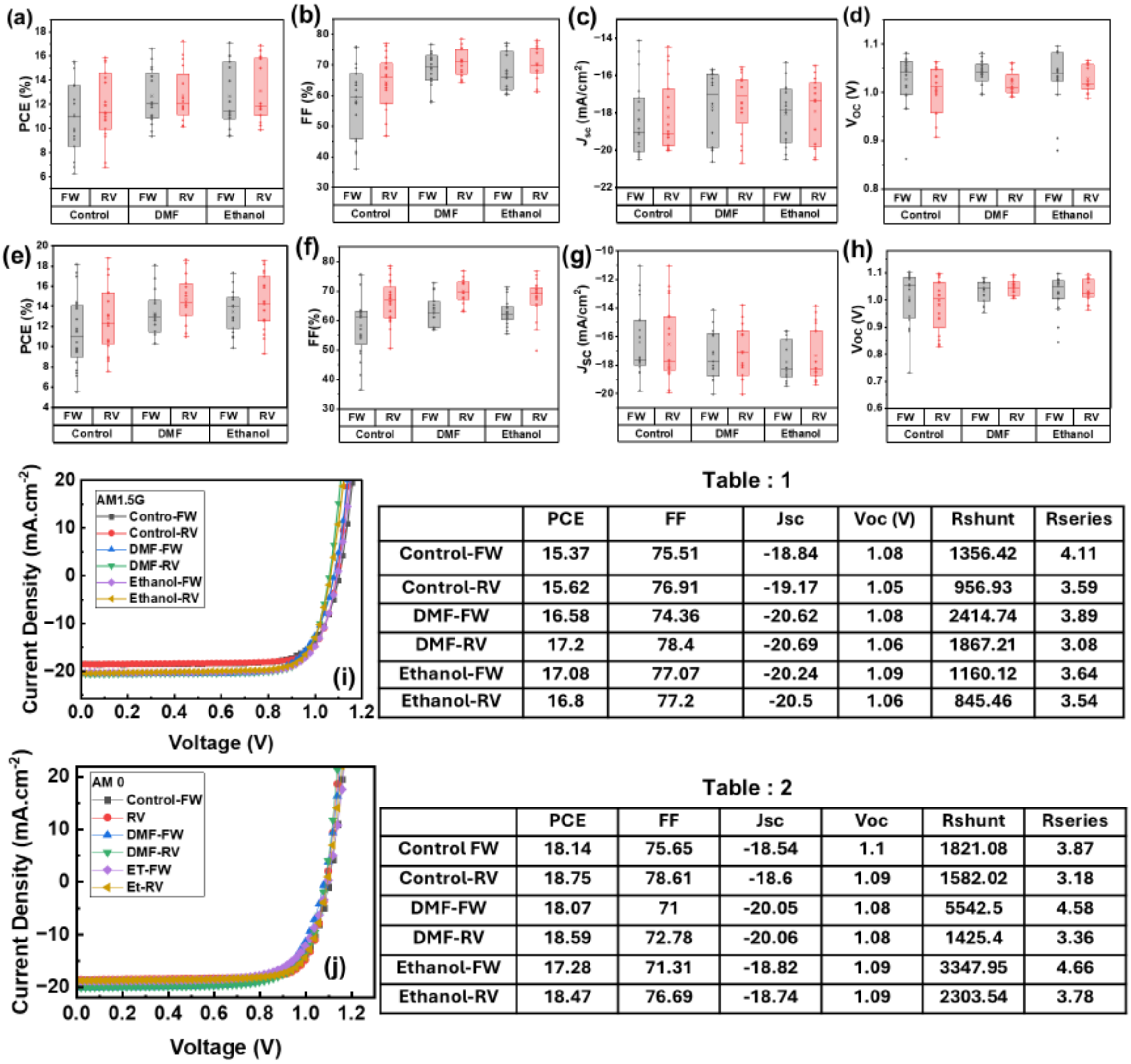

Table : 1

| | PCE | FF | Jsc | Voc (V) | Rshunt | Rseries |
|---|---|---|---|---|---|---|
| Control-FW | 15.37 | 75.51 | -18.84 | 1.08 | 1356.42 | 4.11 |
| Control-RV | 15.62 | 76.91 | -19.17 | 1.05 | 956.93 | 3.59 |
| DMF-FW | 16.58 | 74.36 | -20.62 | 1.08 | 2414.74 | 3.89 |
| DMF-RV | 17.2 | 78.4 | -20.69 | 1.06 | 1867.21 | 3.08 |
| Ethanol-FW | 17.08 | 77.07 | -20.24 | 1.09 | 1160.12 | 3.64 |
| Ethanol-RV | 16.8 | 77.2 | -20.5 | 1.06 | 845.46 | 3.54 |

Table : 2

| | PCE | FF | Jsc | Voc | Rshunt | Rseries |
|---|---|---|---|---|---|---|
| Control FW | 18.14 | 75.65 | -18.54 | 1.1 | 1821.08 | 3.87 |
| Control-RV | 18.75 | 78.61 | -18.6 | 1.09 | 1582.02 | 3.18 |
| DMF-FW | 18.07 | 71 | -20.05 | 1.08 | 5542.5 | 4.58 |
| DMF-RV | 18.59 | 72.78 | -20.06 | 1.08 | 1425.4 | 3.36 |
| Ethanol-FW | 17.28 | 71.31 | -18.82 | 1.09 | 3347.95 | 4.66 |
| Ethanol-RV | 18.47 | 76.69 | -18.74 | 1.09 | 2303.54 | 3.78 |

**Figure 3.** Photovoltaic performance of devices fabricated on control, DMF, and ET-treated 2PACz SAM. (a–d) Box-and-whisker statistics of PCE, FF, $J_{SC}$, and $V_{OC}$ measured under AM1.5G reference spectrum for forward (FW) and reverse (RV) scans. (e–h) Corresponding statistics measured under a AM0 reference spectrum, (i, j) Representative $J$–$V$ curves of the best-performing control, DMF, and ethanol-treated devices under the Xenon/AM1.5G and Pico/AM0 conditions, respectively, with corresponding photovoltaic parameters (PCE, FF, $J_{SC}$, $V_{OC}$, shunt resistance and series resistance) for FW and RV scans summarized in Table 1 (AM1.5G) and Table 2 (AM0).

Following confirmation of their promising photovoltaic performance under AM0 and AM1.5G illumination, the devices underwent *in situ* thermal cycling (-150 to 150 ºC) over 90 min) under electrical bias and space-relevant stressors, including AM0 illumination and a vacuum of $1x10^{-3}$ mbar. Normalised PCE profiles of control, ET treated and DMF treated HTL based devices under thermal cycling are shown in **Fig. 4(a–c),** while the corresponding photovoltaic parameters before (Pre), immediately (Post) and following recovery (RC) are summarised in **Figure 4 (d-g)** and **S4**. The control devices exhibit a pronounced reduction in PCE during heating, followed by fluctuations during cooling and only partial recovery upon returning to room temperature (RT). In comparison, ET-treated devices maintained comparatively stable performance throughout most of the thermal cycle, whereas, DMF-treated devices showed an initial decline in PCE followed by a gradual recovery during cooling, approaching their initial performance at RT.

Following thermal cycling, the control devices retained 81.3% and 86.9% of their initial FW and RV scan PCE, respectively, compared with 90.5% and 78.3% for ET treated devices and 77.6% and 84.0% for DMF-treated devices. The efficiency losses were mainly correlated with FF degradation, with FW FF retention of 84.7%, 94.6% and 80.4% for the control, ET and DMF-treated devices, respectively. In contrast, $J_{SC}$ remained relatively stable, retaining more than 95% of its initial value across all configurations, while $V_{OC}$ exhibited comparatively smaller variations. These findings indicate that thermal cycling-induced efficiency losses were primarily governed by FF degradation rather than substantial declines in $J_{SC}$. The $J–V$ characteristics (Fig. S4) further revealed treatment-dependent changes in series and shunt resistances, suggesting that resistive losses has also contributed to the observed performance changes. Notably, the FW series resistance increased by approximately 79.5% and 55.0% for the control and DMF-treated devices, respectively, whereas ET treated devices exhibited a 31.4% reduction, consistent with their comparatively smaller FW FF losses. However, the simultaneous reduction in shunt resistance suggests that the observed performance evolution reflects competing resistive contributions.

Following the recovery period (RC) of 48 hours, the control devices retained 83.9% (FW) and 82.0% (RV) of their initial PCE, compared with 90.7% (FW) and 87.3% (RV) for ET treated devices and 87.1% in both scan directions for DMF-treated devices. These observations indicate that solvent-treated devices exhibit more pronounced recovery of scan-dependent photovoltaic performance, with ET treated devices maintaining the highest average PCE retention across both scan directions.

The EQE spectra of the control, ET and DMF-treated devices [**Figures. 4(h–j)**] exhibited minimal variations following thermal cycling and recovery, consistent with the relatively stable $J_{SC}$ observed in **Fig. 4(e) and Fig. S4**. All configurations maintained similar spectral responses, with peak EQE values of approximately 85–90% at 450-500 nm and a nearly unchanged long-wavelength cut-off at 775 nm. The preserved spectral response and absorption edge suggest that thermal cycling did not induce substantial changes in the optical bandgap or wavelength-dependent photocurrent generation. Consequently, the observed PCE degradation is unlikely to originate predominantly from changes in the bulk optical properties of the perovskite absorber.

Since the perovskite absorber is the same in all samples and its EQE edge and integrated $J_{SC}$ are essentially unchanged, the observed differences in photovoltaic performance due to thermal cycling and recovery period are most probably associated with the buried 2PACz/perovskite interface rather than with the bulk. Washing a self-assembled monolayer with a solvent is generally expected to remove loosely bound or disordered physiosorbed multilayer 2PACz and may alter the surface coverage, wettability and energetic alignment of the contact. These changes would affect hole extraction and interfacial recombination, which manifest primarily as changes in FF and, to a lesser extent, $V_{OC}$, as observed here. Also, as shown in Figure S5, the relative PCE change (%/°C) further highlights the influence of interfacial treatment on temperature-dependent device performance.

During heating from RT to +150 °C, the control devices exhibited the largest negative coefficients of −0.392% $°C^{-1}$ (FW) and −0.369% $°C^{-1}$ (RV), followed by DMF-treated (−0.215 and −0.187% $°C^{-1}$) and ethanol-treated devices (−0.135 and −0.062% $°C^{-1}$), respectively. Notably, ethanol treatment reduced the magnitude of the heating-stage PCE coefficient by approximately 83% compared with the control under RV scans.

Previous studies on similar triple-cation perovskite solar cells reported PCE temperature coefficients of −0.36% $°C^{-1}$ for PTAA-based devices and −0.12% $°C^{-1}$ for $NiO_x$-based devices, while conventional Si and single-junction GaAs solar cells exhibit approximately −0.45 and −0.21% $°C^{-1}$, respectively. Current space-grade InGaP/GaAs/Ge triple-junction cells exhibit an estimated coefficient of approximately −0.23% $°C^{-1}$. Ethanol treated devices show a smaller heating-stage coefficient despite the simultaneous application of different LEO like stressors, further confirming the robust 2PACz and the subsequent TCA quality on top of it [36]. During the subsequent cooling stage (RT to -150 °C), the DMF treated devices showed a positive temperature coefficient of PCE (~0.07%/°C) whereas the control and ethanol treated devices show relatively lower (less than 0.02%/°C) temperature coefficients. Considering the overall improved microstructural, optoelectronic and photovoltaic properties of the ET-treated TCA films and corresponding devices under thermal cycling, these devices were further investigated for an accelerated thermal stressing (temperature ramp rate of 30°C/min) of 10 cycles for the temperature range of -150 to +150 °C along with other LEO like stressors. The normalised photovoltaic parameters monitored over the ten cycles are shown in **Figure S6** and the corresponding detailed description is given in the Supporting Information. After 10 cycles of accelerated thermal cycling under this extended range of temperature, these devices retained ~65% of its initial PCE.

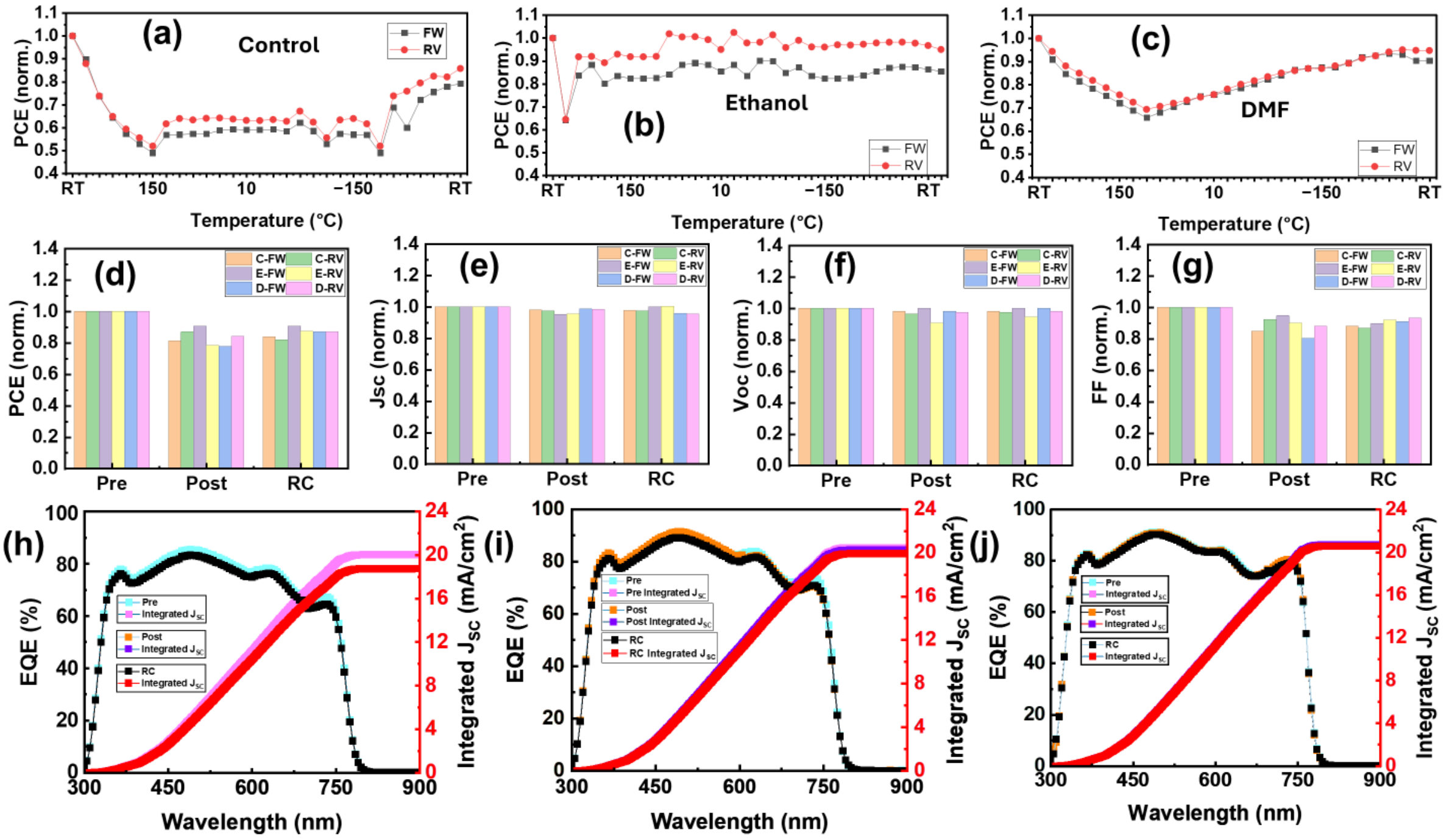

**Figure 4:** *In-situ* thermal cycling and photovoltaic performance of control, ethanol-treated, and DMF-treated perovskite solar cells for the temperature range (-150 to 150 ºC). Normalised PCE measured during thermal cycling for (a) control, (b) ethanol-treated, and (c) DMF-treated devices, obtained from FW and RV *J-V* scans. Comparison of normalised (d) PCE, (e) $J_{SC}$, (f) $V_{OC}$, and (g) FF before thermal testing (Pre), immediately after testing (Post), and following 48 h recovery (RC). EQE spectra and corresponding integrated $J_{SC}$ values for (h) control, (i) ethanol-treated, and (j) DMF-treated devices before and after thermal stress.

To further complement the observations above, and to obtain additional insight for the differences in photovoltaic degradation and recovery discussed in the preceding section, the optical and structural characteristics of ITO/2PACz/TCA stack of the perovskite films before and after thermal treatment were investigated as shown in **Figure 5.** The absorption spectra of the Pre and Post control, ET and DMF-treated samples, shown in **Figure S7(a)** exhibit nearly overlapping profiles, with a consistent absorption onset at approximately 775 nm, corresponding to an optical bandgap of ~1.60 eV [13] . The absence of noticeable changes in absorption intensity or band-edge position suggests that the optical properties of the perovskite films remain largely unaffected by thermal cycling treatment.

The crystalline nature of the thermally cycled Glass/ITO/2PACz/TCA stack films are presented in **Figure 5(a).** All three configurations exhibit similar diffraction patterns, with prominent reflections indexed to the (100), (110), (111), (200), (210), (211) and (220) planes of cubic crystal structure even after thermal cycling. Despite retaining the principal crystalline phase, the films exhibit treatment-dependent changes in the position of the main (100) diffraction reflection. Following thermal cycling, this peak shifts towards lower $2\theta$ values from 13.88° to 13.80° for the control, 13.73° to 13.59° for the ET-treated film and 13.76° to 13.73° for the DMF-treated film **[Figure S7(b)].** According to Bragg's law, these shifts to lower diffraction angles correspond to an increase in interplanar spacing, or lattice expansion. The largest shift observed for the ET-treated film (0.136°), again indicating the structural relaxation of otherwise compressively strained TCA films on 2PACz layers. The uniformly packed 2PACz layer interface properties of the ET-treated 2PACz/TCA films may be permitting this structural relaxation.

The photoluminescence (PL) spectra of the three thermally cycled ITO/2PACz/TCA stack samples **[Figure 5(b)]** exhibit a dominant emission peak. The close agreement in PL peak positions suggests that the band-edge emission characteristics remain largely unaffected following the thermal cycling. Minor differences in emission intensity are observed, with the ET-treated and DMF-treated film stack exhibiting slightly higher peak intensity than the control films. Since during thermal cycling, both the bulk TCA films and 2PACz films undergo different strain/stress gradient across the stack, the PL intensity is a combined reflection of bulk/surface distribution of defects and the extraction of photogenerated carriers by the HTL So a decoupling of the bulk vs interface effect is difficult in this scenario. As shown in Figure 5(c), the ambient photoemission spectroscopy (APS) onset energies of the control, ET-treated and DMF-treated configurations fall within a narrow range of approximately 5.52–5.56 eV. The similar measured ionisation energies indicate that the different interfacial treatments do not produce substantial variations in the post-cycling valence-band-edge positions within the measurement resolution (~50 meV). Further insight into the interfacial energetics was obtained from Kelvin probe measurements **(Figure. S8),** which revealed a decrease in work function from 5.35, 5.29 and 5.32 eV to 5.21, 5.20 and 5.19 eV for the control, ET- and DMF-treated samples, respectively, following thermal cycling. These changes indicate modifications in surface energetics that may influence interfacial energy alignment and charge extraction.

The SEM images of the three thermally cycled samples **[Fig. 5(d–f)]** reveal a grain-like morphology consisting of closely packed domains with distinguishable boundaries. The control film displays domains of varying shapes and dimensions, whereas the ET- and DMF-treated films exhibit relatively well-defined granular structures, with local differences in domain arrangement and surface contrast. Despite these variations, the overall film morphology remains comparable across the three configurations, with no obvious large-scale disruption or delamination observed following thermal cycling.

To quantify the morphological differences, the projected domain-area distributions were analysed from FESEM images acquired before and after thermal cycling, as presented in Fig. S3(a–f). Prior to thermal testing, the control film exhibited a mean projected grain area of 0.028 $\mu m^2$, while the ET- and DMF-treated films showed slightly larger mean areas of 0.030 and 0.029 $\mu m^2$, respectively. Following thermal cycling, the mean domain area decreased to 0.024 $\mu m^2$ for the control, 0.022 $\mu m^2$ for the ET-treated film and 0.025 $\mu m^2$ for the DMF-treated film, corresponding to reductions of approximately 14.2%, 26.6% and 13.7%, respectively. The corresponding domain-area distributions **(Fig. S3(e–f))** reveal a more pronounced shift towards smaller projected areas with a narrower distribution for the ET-treated film following thermal cycling,

When considered alongside the XRD results, the morphological changes reveal a qualitative correspondence between the reduction in projected domain area and the shift in the principal perovskite diffraction peak [**Figure. S7(b)].** In particular, the ET-treated film exhibits both the largest reduction in mean projected domain area (26.6%) and the largest XRD peak shift (0.136°) corresponding to a lattice expansion and reduced FWHM. The improved strain relaxation mechanism in the ET-treated films can account for the better photovoltaic recovery properties of the corresponding devices after thermal cycling. ET-treated configuration retains approximately 84% of its initial PCE immediately after thermal cycling and approximately 89% following recovery **(Fig. S4(b), Table S2**). In comparison, the control configuration retains approximately 84% and 83% of its initial PCE after thermal cycling and recovery, respectively. In a complete p-i-n device stack, the TCA layers near the bottom 2PACz interface experience more compressive strain compared to the top TCA/BCP/PCBM interface. Thus, a strain/stress gradient can exist along the thickness of the TCA films and the surface region is more susceptible for strain relaxation. In contrast, the build-up of strain across the film stack can lead to more permanent performance loss due to cracks and non-uniform domain growth.

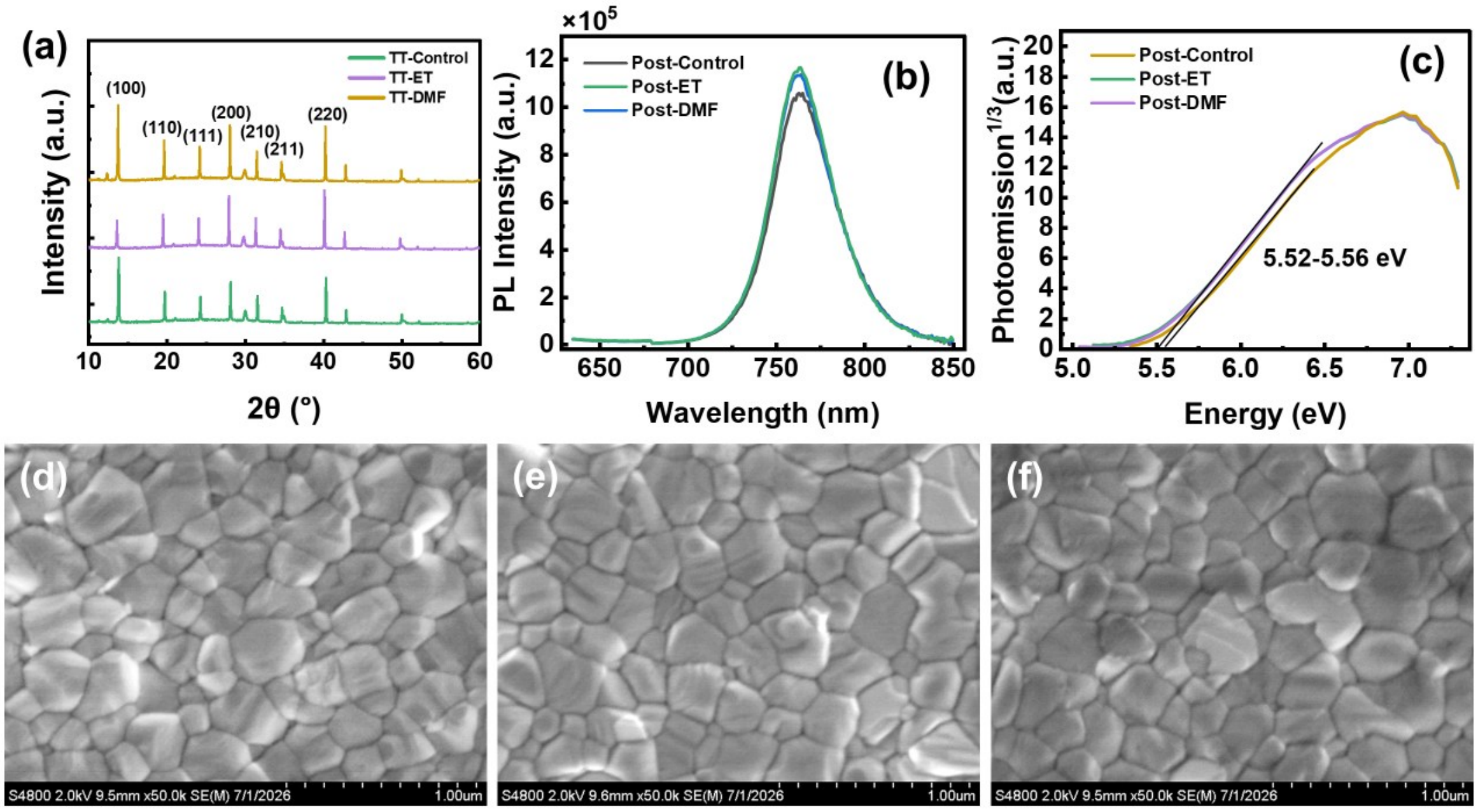

**Figure 5:** Post-thermal-cycling structural, optical, electronic and morphological characterization of partial heterostructure of TCA films deposited on control, ET-treated and DMF-treated 2PACz interlayers. (a) XRD patterns showing the characteristic diffraction reflections. (b) Steady-state PL spectra exhibiting a dominant emission peak. (c) APS spectra showing photoemission onset energies. (d–f) FESEM micrographs of the control, ET-treated and DMF-treated samples, respectively, following thermal cycling. The FESEM images were acquired at 50,000× magnification, with a scale bar of 1 μm.

Alongside photovoltaic characterization, the complete device stacks of all three devices were analysed across the Pre, Post, and Recovery thermal-cycling stages to understand the differences in performance retention. Dark $J–V$ characterization was initially employed to examine the corresponding changes in diode characteristics, leakage current and recombination-related electrical behaviour. The dark $J–V$ characteristics of the control, ET and DMF-treated devices Pre, Post and RC are presented in **Fig. 6(a–c).** In all three pre-cycling cases, the lowest leakage (reverse-bias current) is shown by the ET-treated 2PACz based devices ($\sim 10^{-4}$ mA/cm$^2$ at -0.2 V). After thermal cycling, the control sample and DMF treated 2PACz based samples lose its diode behaviour. The minimal variation in leakage current for the ethanol-treated devices following thermal stressing and also during the recovery phase reflects a more stable and high-quality buried interface. The corresponding dark ideality factor ($n$) extracted from the dark $J–V$ characteristics, is summarised in **Table S4.** Following thermal cycling, $n$ increased from 1.46 to 1.76 for the control and from 1.24 to 1.42 for ET-treated devices, whereas it decreased from 1.30 to 1.10 for DMF-treated devices. Following recovery, $n$ decreased to 1.20 for the control, while increasing to 1.54 and 1.20 for ET and DMF-treated devices, respectively. The corresponding $J_0$ values were $6.01 \times 10^{-3}$, $1.32 \times 10^{-5}$ and $3.81 \times 10^{-6}$ mA $cm^{-2}$. The lower $J_0$ values of the solvent treated HTL based devices further indicates the robust interface in such devices.

Transient photocurrent (TPC) decays were recorded for the control, ET-treated and DMF-treated devices in the pristine (Pre), (Post) and recovery (RC) states [Figure 6 (d-f)]. In all cases, the normalised photocurrent remains at its plateau for approximately 4 µs before falling sharply and reaching the baseline by approximately 9 µs, consistent with extraction of photogenerated carriers on the microsecond timescale. The three sample types differ in how this fast decay responds to stress. For the control devices, the decay edge is displaced to later times after stress, and the recovery device shows the slowest and broadest decay. A single-exponential fit to the decay edge [Figure S9(a)] gives a markedly larger time constant for the recovered state ([$t_1 \approx 9.4$ µs]) than for the pre- and post-stress states ([1.9 and 1.3 µs]). This indicates that stress-induced changes in carrier extraction are not fully reversed in the control devices. In contrast, the decay curves of the ET-treated devices are almost superimposable across all three states [Figure S9 (b)], and the fitted time constants ([ 1.4–1.7 µs]). This suggests that the carrier extraction dynamics are largely unaffected by thermal stress, supporting the above inference (Dark *J-V* characteristics) of better interface quality and coupling with the perovskite active layer. The DMF-treated devices show an intermediate response: the post-stress and recovered decays are shifted slightly to later times (Figure S9(c)), and the fitted time constants increase from [1.3 µs] in the pristine state to [ 1.6–2.9 µs]. Overall, the TPC results suggest that the ET and DMF solvent treatment of the 2PACz layer enhances the robustness of carrier dynamics in such devices and give better resilience to thermal cycling stress, whereas the control devices recover less.

Light intensity–dependent $V_{oc}$ measurements were analyzed for the control, ET-treated, and DMF-treated 2PACz devices across the Pre, Post, and RC states (Figure S10). The control and DMF-treated devices, particularly in the Post and RC stages, exhibit stronger low-intensity $V_{oc}$ drops and pronounced non-linearity below ~0.01 light intensity, consistent with greater shunt/recombination losses after thermal cycling. By contrast, the ET-treated devices maintain a more consistent trend across most of the intensity range (with Pre and RC closely tracking each other before dropping sharply near 0.001), indicating better suppression of severe low-light losses. Analysis of dark *J-V*, TPC and *V*oc vs light intensity of Pre, Post and RC stages of control, ET-treated and DMF treated samples imply that, the reduced PL intensity observed in Figure 5(b) for the thermally cycled control sample is mostly due to higher defect distribution quenching the radiative emission rather than improved charge extraction the 2PACz HTL.

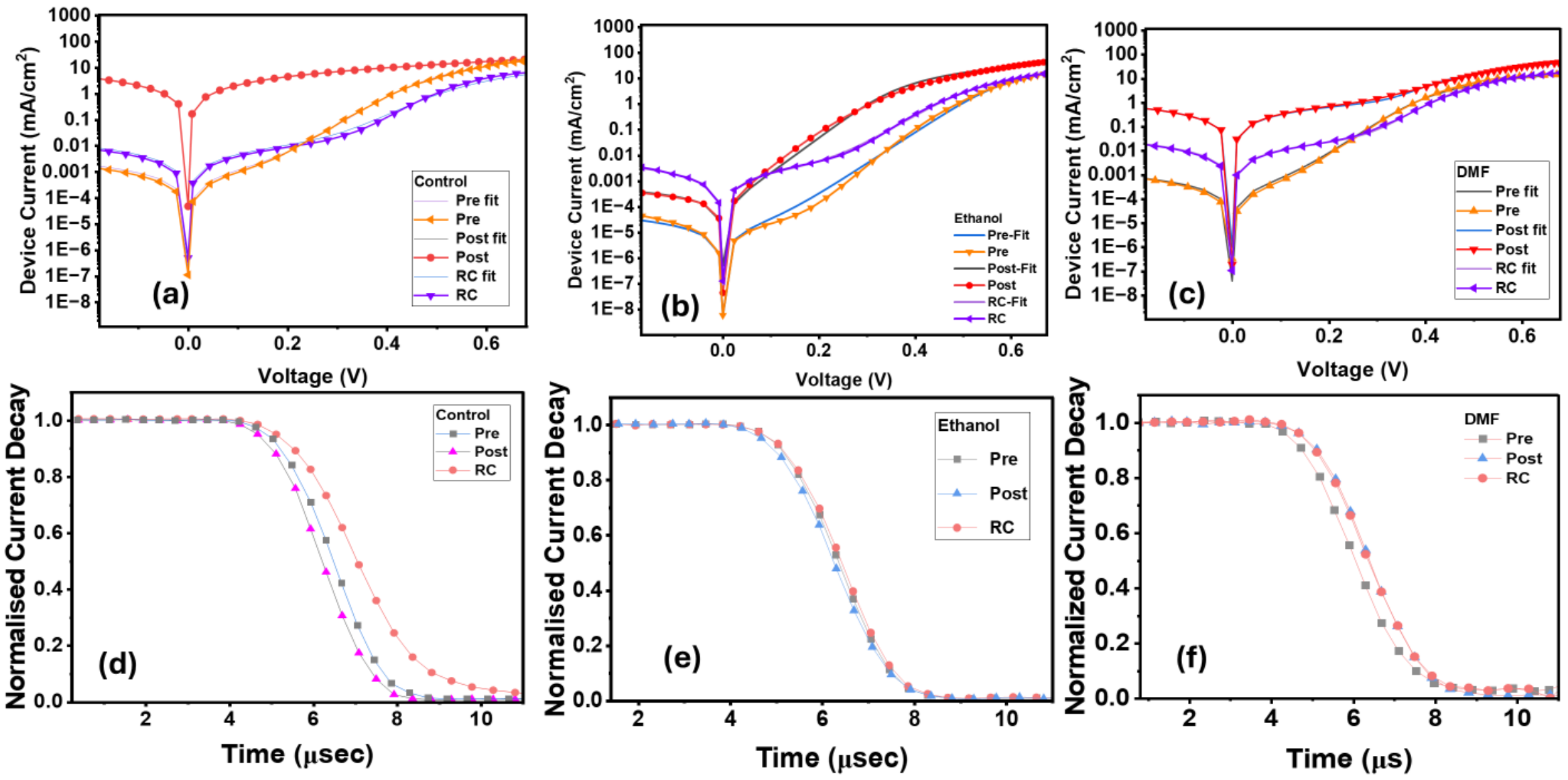

**Figure 6:** (a-c) Dark *J-V* characteristics perovskite solar cells incorporating (a) (control), (b) ET, and (c) DMF-rinsed 2PACz hole-selective interlayers, measured before thermal cycling (Pre), immediately after thermal cycling (Post), and following the recovery period (RC). The symbols represent the experimental dark *J–V* measurements, while the solid lines indicate the corresponding fitted curves. (d-f) Transient photocurrent (TPC) characterisation of the control, ET-treated and DMF-treated devices in the Pre, Post and RC states. (d-f) Normalised TPC decays of the control, ET and DMF devices, respectively.

.

## Conclusion

This study revealed the beneficial influence of ET and DMF solvent-mediated 2PACz HTL on the thermal cycling stability and photovoltaic response of TCA-based perovskite solar cells under LEO space-relevant stress conditions, with ET-treated devices outperforming the control and DMF-treated devices. The origin of this improved thermal stress resilience of ET-treated devices were found to be due to robust 2PACz/TCA interface, better energetic alignment, residual strain relaxation and favorable morphology for faster charge extraction. These attributes suppressed the thermal stress damage of the ET-treated devices for the extended temperature range of -150 to +150 oC, leading to their successful demonstration of multiple thermal cycling still retaining ~65% of its original PCE under this severe stress factors. This study thus unraveled a facile but efficient method of enhancing the thermal cycling tolerance of halide perovskite solar cells under low earth space relevant stressors.

## Conflict of Interest

The authors declare no conflict of interest.

## Acknowledgements

LKJ acknowledges funding from UKRI-FLF through MR/Y011686/1. SV acknowledges the funding from St Leonard’s World Leading Doctoral Studentship.

## Data accessibility

The research data underpinning this publication can be accessed at [REF]

https://doi.org/10.17630/1ec16ebe-cb58-4c01-81f0-d740c7869c40

# References

[1] H. Zhu *et al.*, ‘Long-term operating stability in perovskite photovoltaics’, Sep. 01, 2023, *Nature Research*. doi: 10.1038/s41578-023-00582-w.

[2] N. J. Jeon *et al.*, ‘Compositional engineering of perovskite materials for high-performance solar cells’, *Nature*, vol. 517, no. 7535, pp. 476–480, Jan. 2015, doi: 10.1038/nature14133.

[3] M. V. Khenkin *et al.*, ‘Consensus statement for stability assessment and reporting for perovskite photovoltaics based on ISOS procedures’, *Nat. Energy*, vol. 5, no. 1, pp. 35–49, Jan. 2020, doi: 10.1038/s41560-019-0529-5.

[4] K. Domanski, E. A. Alharbi, A. Hagfeldt, M. Grätzel, and W. Tress, ‘Systematic investigation of the impact of operation conditions on the degradation behaviour of perovskite solar cells’, *Nat. Energy*, vol. 3, no. 1, pp. 61–67, Jan. 2018, doi: 10.1038/s41560-017-0060-5.

[5] Y. C. Zhao, W. K. Zhou, X. Zhou, K. H. Liu, D. P. Yu, and Q. Zhao, ‘Quantification of light-enhanced ionic transport in lead iodide perovskite thin films and its solar cell applications’, *Light Sci. Appl.*, vol. 6, no. 5, May 2017, doi: 10.1038/lsa.2016.243.

[6] C. Eames, J. M. Frost, P. R. F. Barnes, B. C. O’Regan, A. Walsh, and M. S. Islam, ‘Ionic transport in hybrid lead iodide perovskite solar cells’, *Nat. Commun.*, vol. 6, Jun. 2015, doi: 10.1038/ncomms8497.

[7] Y. Shen *et al.*, ‘Strain regulation retards natural operation decay of perovskite solar cells’, *Nature*, vol. 635, no. 8040, pp. 882–889, Nov. 2024, doi: 10.1038/s41586-024-08161-x.

[8] M. Kareem and B. Thaban, ‘Fully 2D Dion-Jacobson perovskite photovoltaics for low Earth orbit space missions’, *Materials Today Physics*, vol. 66, Aug. 2026, doi: 10.1016/j.mtphys.2026.102179.

[9] J. Chen *et al.*, ‘Determining the bonding–degradation trade-off at heterointerfaces for increased efficiency and stability of perovskite solar cells’, *Nat. Energy*, vol. 10, no. 2, pp. 181–190, Feb. 2025, doi: 10.1038/s41560-024-01680-x.

[10] I. Z. C. Bautista, Y. Shuzhang, T. Ma, and M. Cho, ‘Perovskite solar cell for space application’, in *Proceedings of the International Astronautical Congress, IAC*, International Astronautical Federation, IAF, 2019. doi: 10.1039/d6se00770h.

[11] M. Gao, N. Y. Nia, and N. Vaidya, ‘Photovoltaics for space applications’, Dec. 01, 2026, *Springer Nature*. doi: 10.1038/s44172-026-00701-9.

[12] B. L. Williams, S. N. Habisreutinger, N. Beaumont, F. Schoofs, and E. Crossland, ‘Advancing perovskite photovoltaics lifetimes with high-impact research—An industrial perspective’, *Cell Press Blue*, p. 100105, Aug. 2026, doi: 10.1016/j.cpblue.2026.100105.

[13] M. Saliba *et al.*, ‘Cesium-containing triple cation perovskite solar cells: Improved stability, reproducibility and high efficiency’, *Energy Environ. Sci.*, vol. 9, no. 6, pp. 1989–1997, Jun. 2016, doi: 10.1039/c5ee03874j.

[14] Y. H. Seo, J. H. Kim, D. H. Kim, H. S. Chung, and S. I. Na, ‘In situ TEM observation of the heat–induced degradation of single– and triple–cation planar perovskite solar cells’, *Nano Energy*, vol. 77, Nov. 2020, doi: 10.1016/j.nanoen.2020.105164.

[15] G. Li *et al.*, ‘Highly efficient p-i-n perovskite solar cells that endure temperature variations’. [Online]. Available: https://www.science.org

[16] K. Sun *et al.*, ‘Insights into the operational stability of wide-bandgap perovskite and tandem solar cells under rapid thermal cycling’, *Nature Communications*, vol. 17, no. 1, Dec. 2026, doi: 10.1038/s41467-025-68219-w.

[17] C. Yilmaz *et al.*, ‘Perovskite solar cells with enhanced thermal fatigue resistance under extreme temperature cycling’, *Nature Communications*, vol. 17, no. 1, Dec. 2026, doi: 10.1038/s41467-026-70293-7.

[18] T. S. Krause, K. T. VanSant, A. Lininger, K. Crowley, T. J. Peshek, and L. McMillon-Brown, ‘Thermal Performance of Perovskite-Based Photovoltaics for Operation in Low Earth Orbit’, *Solar RRL*, vol. 7, no. 21, Nov. 2023, doi: 10.1002/solr.202300468.

[19] D. Yun *et al.*, ‘Interfacial stability of organic-based hole transport layers in perovskite photovoltaics for space-like thermal environments’, *Communications Engineering*, vol. 5, no. 1, Dec. 2026, doi: 10.1038/s44172-026-00695-4.

[20] X. Lu *et al.*, ‘Reliable In Situ Probing of Perovskite Solar Cells Under Space-Relevant Vacuum-Thermal Cycling’, *Solar RRL*, vol. 10, no. 6, Mar. 2026, doi: 10.1002/solr.202500753.

[21] J. Wu *et al.*, ‘Hierarchical interfacial anchoring for durable perovskite solar cells’, 2026. [Online]. Available: https://www.science.org

[22] H. Tang *et al.*, ‘Reinforcing self-assembly of hole transport molecules for stable inverted perovskite solar cells’. [Online]. Available: https://www.science.org

[23] A. Farag *et al.*, ‘Evaporated Self-Assembled Monolayer Hole Transport Layers: Lossless Interfaces in p-i-n Perovskite Solar Cells’, *Adv. Energy Mater.*, vol. 13, no. 8, 2023, doi: 10.1002/aenm.202203982.

[24] A. Kulkarni *et al.*, ‘A Universal Strategy of Perovskite Ink - Substrate Interaction to Overcome the Poor Wettability of a Self-Assembled Monolayer for Reproducible Perovskite Solar Cells’, *Adv. Funct. Mater.*, vol. 33, no. 47, Nov. 2023, doi: 10.1002/adfm.202305812.

[25] A. Al-Ashouri *et al.*, ‘Wettability Improvement of a Carbazole-Based Hole-Selective Monolayer for Reproducible Perovskite Solar Cells’, *ACS Energy Lett.*, vol. 8, no. 2, pp. 898–900, Feb. 2023, doi: 10.1021/acsenergylett.2c02629.

[26] J. B. Landgraf *et al.*, ‘Understanding Postdeposition Treatments of Hole-Transporting Self-Assembling Molecules for Perovskite/Silicon Tandem Solar Cells’, *Adv. Funct. Mater.*, vol. 35, no. 49, Dec. 2025, doi: 10.1002/adfm.202508186.

[27] I. D. Baikie, A. C. Grain, J. Sutherland, and J. Law, ‘Dual mode Kelvin probe: Featuring ambient pressure photoemission spectroscopy and contact potential difference’, in *Energy Procedia*, Elsevier Ltd, 2014, pp. 48–56. doi: 10.1016/j.egypro.2014.12.341.

[28] R. Hull, U. Chennupati Jagadish, A. M. Richard Osgood, N. York, and U. Jürgen Parisi, ‘Springer Series in Materials Science’. [Online]. Available: http://www.springer.com/series/856

[29] R. Grzibovskis *et al.*, ‘Energy-Level Interpretation of Carbazole Derivatives in Self-Assembling Monolayer’, *Molecules*, vol. 29, no. 9, May 2024, doi: 10.3390/MOLECULES29091910.

[30] T. Wu *et al.*, ‘Self-Assembled Monolayer Hole-Selective Contact for Up-Scalable and Cost-Effective Inverted Perovskite Solar Cells’, Aug. 08, 2024, *John Wiley and Sons Inc*. doi: 10.1002/adfm.202316500.

[31] A. Al-Ashouri *et al.*, ‘Conformal monolayer contacts with lossless interfaces for perovskite single junction and monolithic tandem solar cells’, *Energy Environ. Sci.*, vol. 12, no. 11, pp. 3356–3369, Nov. 2019, doi: 10.1039/c9ee02268f.

[32] C. A. F. Morales *et al.*, ‘Multilayer Formation, Interfacial Binding, and Stability of Self-Assembled Molecules in Perovskite Solar Cells’, *J. Am. Chem. Soc.*, vol. 147, no. 52, pp. 48136–48146, Dec. 2025, doi: 10.1021/jacs.5c15955.

[33] S. Mariotti *et al.*, ‘Unraveling the Morphological and Energetic Properties of 2PACz Self-Assembled Monolayers Fabricated With Upscaling Deposition Methods’, *Energy and Environmental Materials*, vol. 8, no. 2, Mar. 2025, doi: 10.1002/eem2.12825.

[34] L. Li *et al.*, ‘Buried Interface Chelating Molecular Bridge Strategy Enables Highly Efficient and Stable Inverted Perovskite Solar Cells’, *Advanced Materials*, vol. 38, no. 10, Feb. 2026, doi: 10.1002/adma.202518406.

[35] *2016 IEEE 43rd Photovoltaic Specialists Conference*. IEEE, 2016.

[36] T. Moot *et al.*, ‘Temperature Coefficients of Perovskite Photovoltaics for Energy Yield Calculations’, *ACS Energy Lett.*, vol. 6, no. 5, pp. 2038–2047, May 2021, doi: 10.1021/acsenergylett.1c00748.